\documentclass[journal,twoside,web]{ieeecolor}
\usepackage{generic}
\usepackage{cite}
\usepackage{amsmath,amssymb,amsfonts}
\usepackage{algorithm,algorithmic}
\usepackage{graphicx}
\usepackage{textcomp}
\usepackage{booktabs}   
\usepackage{multirow}   
\usepackage{float}
\usepackage{hyperref}
\hypersetup{hidelinks=true}

\def\BibTeX{{\rm B\kern-.05em{\sc i\kern-.025em b}\kern-.08em
    T\kern-.1667em\lower.7ex\hbox{E}\kern-.125emX}}
\begin{document}

\title{NeoGut: Multi-Label Neonatal Bowel Sound Segmentation Framework}

\author{Hosna Nasiriyan Rad, Archana Priyadarshi, Stephanie Morakeas,
Mark Tracy, Alistair McEwan, Atul Malhotra, and Faezeh Marzbanrad,
\IEEEmembership{Senior Member, IEEE}%
\thanks{This work has been submitted to the IEEE for possible publication. Copyright may be transferred without notice, after which this version may no longer be accessible.}
\thanks{(Corresponding author: Alistair McEwan.)}
\thanks{Hosna Nasiriyan Rad and Faezeh Marzbanrad are with the
Department of Electrical and Computer Systems Engineering,
Monash University, Clayton, VIC 3800, Australia
(e-mails: hosna.nasiriyanrad@monash.edu;
faezeh.marzbanrad@monash.edu).}
\thanks{Archana Priyadarshi, Stephanie Morakeas, and Mark Tracy
are with the Department of Neonatology, Westmead Hospital
Neonatal Intensive Care Unit, Sydney, NSW, Australia.
Archana Priyadarshi is also with the Grace Neonatal Intensive
Care Unit, The Children's Hospital at Westmead, Sydney,
NSW, Australia
(e-mails: archana.priyadarshi@health.nsw.gov.au;
mark.tracy@health.nsw.gov.au).}
\thanks{Alistair McEwan is with the School of Biomedical
Engineering, The University of Sydney, Camperdown,
NSW 2006, Australia
(e-mail: alistair.mcewan@sydney.edu.au).}
\thanks{Atul Malhotra is with Monash Newborn,
Monash Children's Hospital, and the Department of Paediatrics,
Monash University, Clayton, VIC 3800, Australia
(e-mail: Atul.Malhotra@monash.edu).}
}

\maketitle

\begin{abstract}
 Neonatal feeding relies on gastrointestinal motility, yet objective and non-invasive assessment of intestinal activity remains challenging. Bowel-sound analysis provides a non-invasive means of evaluating intestinal activity, but automated analysis is complicated by low-amplitude sounds and co-occurring physiological and environmental interference in the neonatal intensive care unit (NICU). This study investigates robust neonatal bowel-sound analysis under acoustic interference and extends conventional binary peristaltic-sound detection to multi-label recognition of co-occurring acoustic sources. We first evaluate binary peristaltic-sound detection with noise-aware training using an Audio Spectrogram Transformer (AST)-based approach. We then propose NeoGut, a flexible, backbone-agnostic multi-label framework for simultaneous recognition of peristaltic sounds, heart sounds, rubbing artefacts, and environmental noise. Its modular design allows different pretrained audio representations to be substituted within the same architecture. This flexibility is demonstrated using AST, BEATs, and HuBERT models on abdominal recordings from 49 neonates, evaluated using leave-one-subject-out cross-validation. The binary approach achieved an accuracy of 0.936, AUC of 0.925, and macro-F1 of 0.834. In the multi-label task, NeoGut-AST achieved micro-F1 and macro-F1 scores of 0.882 and 0.843, respectively, after temporal post-processing with a hidden semi-Markov model (HSMM), while NeoGut-BEATs achieved the highest environmental-noise F1-score of 0.780. These results demonstrate the feasibility and versatility of a modular, backbone-agnostic framework for multi-label analysis of co-occurring acoustic sources in neonatal abdominal recordings. The source code is publicly available to support reproducibility and further development (\url{https://bitbucket.org/fmarzbanrad/neogut/}).
\end{abstract}


\section{Introduction}
\label{sec:introduction}

\IEEEPARstart{A}{}dequate nutrition during the neonatal period is essential
for growth and development, yet establishing and maintaining effective enteral
feeding is challenging, particularly in preterm infants~\cite{ref1,ref2}.
Feeding intolerance is particularly common in preterm infants and may result in periods of feed cessation and gut rest, delaying advancement to full enteral feeds~\cite{ref1}. Importantly,
neonatal feeding extends beyond the successful intake of milk and involves a
sequence of physiological processes, from oral feeding and swallowing to
gastrointestinal transit and intestinal motility~\cite{ref3}. Gastrointestinal motility therefore represents an important component of the neonatal feeding process and is closely associated with feeding tolerance~\cite{ref1}.

Bowel sounds are acoustic manifestations of gastrointestinal activity,
generally associated with the movement and interaction of gas, liquid, and
other intraluminal contents during periods of intestinal contractions~\cite{ref4}. Because
these signals can be acquired non-invasively from the abdominal surface, their
acoustic and temporal characteristics have been investigated as potential
surrogate markers of gastrointestinal function~\cite{ref4,ref5}. Conventional bowel
auscultation, however, provides only a brief and subjective assessment of an
intermittent physiological process, and it is influenced by operator
experience and environmental interference. Even a 3-min auscultation, in
neonatal practice, represents less than 1\% of a 24-h period, which limits its
ability to characterize changes in gastrointestinal acoustic activity over
time~\cite{ref5}. Digital recording and automated analysis therefore offer the
potential for a more objective and prolonged assessment of bowel sounds, complementing other measures of neonatal gastrointestinal activity, such as point-of-care abdominal ultrasound~\cite{ref5,ref6}.

Computational bowel-sound research has predominantly focused on adult
populations, with acquisition and evaluation conditions varying substantially
across studies. Previous approaches have included controlled acquisition
protocols, balanced datasets, and selected subsets of recordings, while more
recent studies have investigated continuous wearable monitoring devices under less constrained conditions, in which bowel sounds occupy only a small fraction of the recording time~\cite{ref7,ref8}. Baronetto et al.~\cite{ref8}, for example, evaluated bowel-sound event spotting
using approximately 136 h of continuous wearable recordings from 27 adults,
with a bowel-sound ratio of only 0.0089, using an AudioSet-pretrained multiscale
Efficient-U-Net. They achieved a median F1-score of 0.73 across participants.
Their analysis further showed that performance varied with event sparsity and
noise level: at the observed bowel-sound ratio, 73\% of bowel sounds were
recognized with 72\% precision, whereas precision exceeded 83\% at bowel-sound
ratios above 0.05; at signal-to-noise ratios above 4 dB, more than 83\% of
bowel sounds were recognized, with precision between 77\% and 86\%.
These findings highlight the importance of event sparsity and background noise
when evaluating bowel-sound detection performance.

Neonatal bowel-sound monitoring presents challenges that extend beyond the acoustic properties of the bowel sounds themselves. Although recording bowel sounds in the clinical environment where neonates receive care is important, neonatal intestinal sounds can be weak~\cite{ref9}. Infant-related physiological sounds, such as heart and respiratory sounds, artefacts such as rubbing noise, and environmental noise from surrounding equipment and respiratory support may also occur simultaneously with bowel sounds, making isolated assessment and analysis of bowel sounds challenging~\cite{ref9,ref10,ref11,ref12}. In addition, the recording method must be non-invasive, reliable, and suitable for vulnerable preterm infants~\cite{ref11,ref12}. Additional considerations include abdominal distension associated with continuous positive airway pressure (CPAP belly)~\cite{ref9} and the need for gentle contact with the abdominal skin. Earlier neonatal bowel-sound monitoring studies have raised concerns that background room noise and other acoustic interference could degrade recording quality and, in some cases, limit reliable bowel-sound analysis~\cite{ref11}. Peristaltic activity, in particular, may occur together with heart sounds, rubbing artefacts, and environmental noise rather than as an isolated acoustic event, so simply removing contaminated intervals may also discard relevant gastrointestinal activity. Neonatal bowel-sound analysis should therefore be considered not only as the detection of peristaltic sounds, but as the recognition of clinically important gastrointestinal activity within a complex and potentially overlapping acoustic environment.

Our previous work demonstrated the feasibility of
subject-independent automated peristaltic-sound detection in neonatal
abdominal recordings using a binary peristaltic/non-peristaltic
classification~\cite{ref9,ref10}. In these recordings, however, physiological and environmental interference were incorporated within the non-peristaltic class rather than explicitly characterized. Improving the robustness of such approaches to acoustic interference is also important for their application to recordings obtained in realistic neonatal environments. We therefore extend this previous work in two directions: first, by evaluating binary neonatal bowel-sound detection with noise-aware training and comparing it with a previously developed neonatal method; and second, by reformulating neonatal abdominal-sound analysis as a multi-label classification and identification problem to enable the simultaneous recognition of peristaltic sounds, heart sounds, rubbing artefacts, and environmental noise.

Although studies of automated bowel-sound analysis in neonates remain limited, recent work in adult populations have explored pretrained audio
representations for gastrointestinal acoustic analysis. Mansour et al.
compared conventional machine-learning and deep-learning approaches with
pretrained audio models, including HuBERT and wav2vec 2.0, for bowel-sound
detection and pattern classification~\cite{ref13}. A subsequent study
investigated pretrained Audio Spectrogram Transformer (AST) representations for bowel-sound pattern classification following automated event segmentation~\cite{ref14}. These studies suggest that representations learned from large external audio datasets may be transferable to bowel-sound analysis. Although these studies considered adult recordings and bowel-sound or bowel-pattern classification rather than simultaneous recognition of overlapping acoustic sources in neonatal abdominal recordings, they represent pioneering advances in this field. Prior work in adults has also distinguished bowel sounds from other acoustic events, including speech, rubbing, coughing, snoring, and groaning, using sound-event detection~\cite{ref18}. In this study, we investigate the transferability of three pretrained audio representations: AST~\cite{ref15}, HuBERT~\cite{ref16}, and BEATs~\cite{ref17}; to neonatal bowel-sound analysis.

Beyond improving binary detection, this study reformulates neonatal
abdominal-sound analysis as a multi-label acoustic-source recognition problem.
Rather than grouping physiological and environmental interference into a
single non-peristaltic category, the proposed formulation allows peristaltic
sound, heart sound, rubbing noise, and environmental noise to be identified
simultaneously within the same analysis window. This multi-label formulation is particularly relevant to neonatal recordings, in which these sources may overlap rather than occur as mutually exclusive events. We therefore propose the NeoGut framework, which combines pretrained audio representations with handcrafted acoustic information, parameter-efficient backbone adaptation, task-specific auxiliary supervision, and temporal post-processing. The framework is evaluated using subject-independent recordings from 49 neonates.

\subsection*{Statement of Contributions}
The main contributions of this study are as follows:

\begin{itemize}

\item \textbf{A noise-aware approach to neonatal peristaltic-sound
detection:} With training by augmented real-world noise recordings from a tertiary neonatal intensive care unit (NICU) setting, the proposed AST-based model substantially improves peristaltic-sound detection compared with a previously developed method~\cite{ref10} under the same experimental setting.

\item \textbf{A multi-label formulation of neonatal abdominal-sound
analysis:} Existing neonatal bowel sound segmentation approaches reduce the task to
peristaltic/non-peristaltic classification. The proposed formulation
identifies peristaltic sound, heart sound, rubbing noise, and
environmental noise simultaneously within each analysis window, so that
co-occurring interference is characterized rather than discarded.

\item \textbf{NeoGut, a flexible and backbone-agnostic multi-label
framework:} Instead of a model tied to a single pretrained representation,
NeoGut allows different pretrained audio backbones to be substituted
within the same architecture. Implemented with three substantially
different backbones (AST, BEATs, and HuBERT), it revealed label-specific
differences between backbones, particularly for the noise-related labels,
indicating that the backbone can be selected according to the target
application.

\item \textbf{An open-source implementation:} The complete NeoGut framework, including its AST, BEATs, and HuBERT implementations, is made publicly available, providing a reproducible baseline for future research
in neonatal abdominal-sound analysis.
\end{itemize}

\begin{figure*}[!t]
    \centering
    \includegraphics[width=\textwidth]{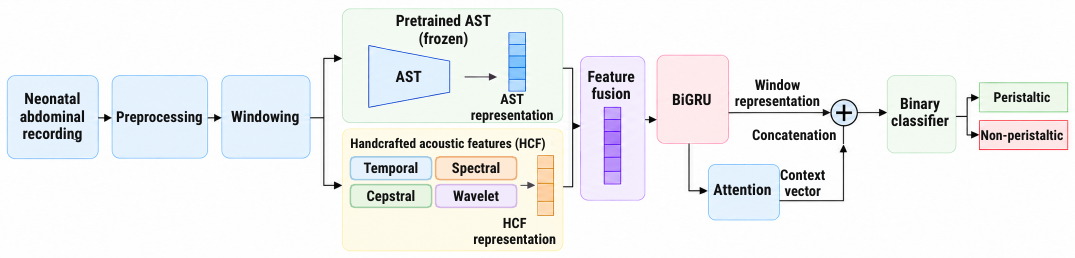}
    \caption{Overview of the proposed framework for binary neonatal peristaltic-sound detection.}
    \label{fig:binary_framework}
\end{figure*}

\section{Materials and Methods}
\label{sec:methods}

\subsection{Dataset}
\label{subsec:dataset}

The neonatal abdominal sound dataset used in this study was previously
collected from 49 newborn infants admitted to a tertiary NICU, as described in~\cite{ref9}. The infants had a median gestational age at birth of 33 weeks (range, 27--43 weeks) and a median birth weight of 1,892 g (range, 580--4,600 g). Recordings were obtained between days 1 and 133 of life. The study was approved by Western Sydney
Local Health District Human Research Ethics Committee on
12 Apr 2018 (LNR/17/WMEAD/516), and informed consent was obtained from each participant's parent.
Briefly, abdominal sounds were
acquired using a 3M Littmann Model 3200 digital stethoscope operating in
diaphragm mode. For each infant, an approximately 60-s recording was obtained
from the right lower quadrant of the abdomen while the infant was positioned
supine. The recordings were acquired at a sampling frequency of 4 kHz and
transferred to a research computer via Bluetooth. The recordings were
annotated in ELAN by an expert neonatologist with simultaneous ultrasound
used to support the annotation process. The annotations identified the onset
and duration of peristaltic sounds, heart sounds, and different types of
NICU-related acoustic interference~\cite{ref9}. In the present study, these
annotations were used to formulate a multi-label abdominal-sound recognition
task in which peristaltic activity, heart sounds, rubbing artefacts, and
environmental noise could occur simultaneously within the same analysis
segment.

\subsection{Signal Preprocessing and Label Formulation}
\label{subsec:preprocessing}

For the proposed binary and multi-label experiments, a common preprocessing
pipeline was applied prior to classification. Each signal was band-pass
filtered between 20 and 1800 Hz using a Butterworth filter, within the
frequency range supported by the digital stethoscope used for data
acquisition~\cite{ref9}. Upper cutoff frequencies of 1800, 1900, and 2000 Hz
were evaluated using the BEATs development backbone and yielded comparable
performance; therefore, 1800 Hz was retained. The signals were then resampled
from 4 kHz to 16 kHz for compatibility with the pretrained audio models. Multi-label acoustic-source recognition
used 6-s windows, following previous analysis of this neonatal
dataset~\cite{ref9}, with chronological ordering and subject identity retained
for temporal modelling and subject-independent evaluation.

Previous work on this dataset formulated neonatal bowel-sound analysis as
binary peristaltic/non-peristaltic classification~\cite{ref9,ref10}. In the
present study, this binary task was initially retained for the robustness experiment,
while the recordings were additionally reformulated for multi-label
acoustic-source recognition. Each window was represented by four binary labels:
peristaltic sound, heart sound, rubbing noise, and environmental noise, with
the latter combining alarm, monitor, and talking noise.

Labels were assigned independently from the temporal annotations and were
considered positive if the corresponding event overlapped the 6-s window.
Thus, multiple acoustic sources could be active simultaneously within the
same window, preserving the co-occurring nature of neonatal abdominal sounds. Table~\ref{tab:label_distribution} shows the prevalence of the four acoustic
labels across the 2,665 analysis windows. Peristaltic and heart sounds were
the most prevalent labels, whereas rubbing and environmental noise occurred
less frequently. Labels were not mutually exclusive, and multiple acoustic
sources could occur within the same window.

\begin{table}[!tb]
\caption{Distribution of Positive Acoustic Labels}
\label{tab:label_distribution}
\centering
\begin{tabular}{lcc}
\toprule
\textbf{Label} & \textbf{Positive windows} & \textbf{Prevalence (\%)} \\
\midrule
Peristaltic sound   & 2456 & 92.2 \\
Heart sound         & 2289 & 85.9 \\
Rubbing noise       & 1170 & 43.9 \\
Environmental noise & 907  & 34.0 \\
\bottomrule
\end{tabular}
\end{table}

\subsection{Binary Peristaltic-Sound Detection}
\label{subsec:binary}

To assess the robustness of neonatal peristaltic-sound detection in the
presence of acoustic interference, the binary task was formulated as
classification of each analysis window as either peristaltic or
non-peristaltic. For the final binary experiment, the abdominal recordings
were segmented, and window labels were determined based on expert
annotations. To increase robustness to acoustic interference, available
recordings of  continuous positive airway pressure (CPAP) noise,
bubble CPAP, bubbling-water noise produced by nasal bubble CPAP devices, infant crying, and heart sounds were incorporated into the
training data. Each external noise recording was divided into 6-s windows and treated as an independent pseudo-subject assigned to the non-peristaltic class. These additional noise samples were included
only during training; they were not introduced into the validation or held-out test sets. This design allowed the model to learn a broader representation of non-peristaltic acoustic variability while preserving subject-independent evaluation on the original neonatal abdominal recordings.

The proposed binary classifier combined representations extracted from a pretrained AST with handcrafted features (HCF). AST was initialized from an AudioSet-finetuned checkpoint and kept frozen during training. For each 6-s window, the AST representation was concatenated with HCF, including temporal, spectral, cepstral, and wavelet-based descriptors, for classification. The fused representations were processed as temporally ordered subject-level sequences using a bidirectional gated recurrent unit (BiGRU) with 128 hidden units in each direction. An attention mechanism was then applied across the sequence to obtain a global context representation, which was concatenated with the BiGRU output of each window before binary classification. A weighted cross-entropy loss was used to compensate for class imbalance, with class weights computed exclusively from the real neonatal training recordings. HCF normalization was also fitted using training data only. An overview of the proposed binary classification framework is shown in Fig.~\ref{fig:binary_framework}.

For comparison, the previously developed method in~\cite{ref10} was
re-evaluated under the same noise-aware experimental setting. Therefore, the
results reported for this method correspond to its performance under the
acoustic-interference setting used in the present study, rather than to the
results originally reported in~\cite{ref10}.

\subsection{Multi-Label Classification}
\label{subsec:multilabel}

In the multi-label acoustic-source recognition task, each analysis window was
represented by four binary targets corresponding to peristaltic sound, heart
sound, rubbing noise, and environmental noise, allowing multiple acoustic
sources to be simultaneously active within the same window. To investigate
the effect of the pretrained audio representation, three pretrained audio
backbones, AST, HuBERT, and BEATs, were initially evaluated as frozen feature
extractors within the same multi-label framework. All three backbones were
evaluated using the same leave-one-subject-out cross-validation (LOSOCV) 
strategy.

\begin{figure}[!t]
    \centering
    \includegraphics[width=\columnwidth]{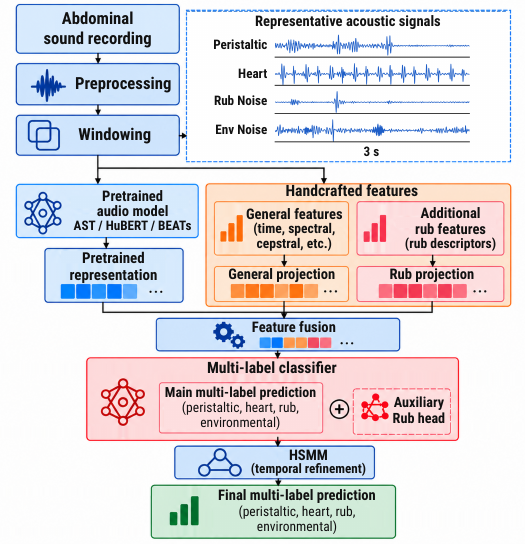}
    \caption{Overview of the proposed NeoGut framework for multi-label neonatal abdominal acoustic-source recognition.}
    \label{fig:framework}
\end{figure}

Following the backbone comparison, the selected pretrained representation
was used to develop the proposed NeoGut framework. NeoGut combines a
pretrained audio backbone with handcrafted acoustic information and
task-specific adaptation for multi-label recognition of neonatal abdominal
sounds. The HCF included waveform statistics, skewness, kurtosis, energy and spectral-shape descriptors, Mel-frequency cepstral coefficients (MFCCs) and their derivatives, log-mel band energies, and wavelet subband energies. In addition to these general acoustic features, waveform and spectral-domain descriptors were incorporated to provide complementary information for rubbing-noise
recognition. In the final framework, these feature groups were processed
through separate feature-projection branches and subsequently fused with the
pretrained audio representation. Because rubbing noise was a particularly challenging interference source, an auxiliary prediction head was incorporated to provide additional task-specific supervision for its recognition. The resulting configurations are referred to as NeoGut-BEATs, NeoGut-AST, and NeoGut-HuBERT when using BEATs, AST, and HuBERT, respectively. BEATs was selected for the primary framework development and ablation experiments on the basis of the initial frozen-backbone comparison, while the final NeoGut architecture was subsequently evaluated with all three backbones.

In the final NeoGut architecture, the general and additional feature groups
were processed through separate projection branches before being concatenated
with the pretrained audio representation. The fused representation was
processed by a multilayer perceptron (MLP) to produce independent logits for
the four acoustic-source labels. The auxiliary head was trained to predict the
presence of rubbing noise, while the main classifier predicted all four
acoustic-source labels. During training, the auxiliary rubbing-noise loss was
combined with the main multi-label binary cross-entropy (BCE) loss. In
inference, the rubbing-noise probabilities from the main and auxiliary outputs
were combined using a fusion weight selected exclusively from the validation
data.

Parameter-efficient adaptation of the pretrained audio backbone was performed
using low-rank adaptation (LoRA). Rather than fine-tuning the complete
pretrained model, LoRA introduced trainable low-rank updates into selected
attention projections while the original backbone parameters remained frozen.
The LoRA parameters were optimized jointly with the downstream feature-fusion
and classification components.

Because the prevalence of the four acoustic sources was imbalanced, class-weighted binary cross-entropy was used during training, with the positive weight for each label calculated from the positive and negative samples in the corresponding training fold. Additional acoustic recordings were incorporated only into the training data. AudioSet was screened for acoustic categories representative of environmental interference relevant to neonatal recordings. Environmental-noise examples included 10 infant-cry recordings (mean duration: 11.60 s), 10 speech recordings (16.78 s), 10 alarm recordings (14.38 s), and 7 silence recordings (15.54 s) selected from AudioSet, together with 8 CPAP respiratory support recordings of 10 s each from our reference-noise dataset. In addition, 20 rubbing-noise recordings of 10 s each were included for the rubbing-noise label. Each external recording was treated as an independent pseudo-subject and assigned only its corresponding noise label. These additional recordings were excluded from validation and test data and were not used to estimate the temporal-model parameters.

To account for the temporal persistence of the acoustic sources, the
window-level probability sequence for each label was subsequently processed
using a separate two-state HSMM. The transition
probabilities, state-duration distributions, and initial-state probabilities
were estimated exclusively from the neonates in the training recordings in each fold. The
classifier probabilities were used as HSMM observations with Laplace emission
distributions, and the emission scale parameter was selected using the
validation subjects. This label-specific formulation modelled the temporal
behaviour and state duration of each acoustic source independently. An
overview of the proposed multi-label neonatal bowel-sound analysis framework
is presented in Fig.~\ref{fig:framework}.

\subsection{Training and Subject-Independent Evaluation}
\label{subsec:training}

A subject-independent evaluation strategy was used for both the binary and
multi-label experiments. LOSOCV
was performed, with one held-out neonate for testing in each fold
and the remaining neonates' data used for model development. Validation data, comprising 20\% of the subjects
used only from the neonates in non-test sets and used for model selection and
hyperparameter tuning. Thus, the neonates in the test set remained completely unseen
during training and parameter selection.

For the binary experiment, class imbalance was addressed using class-weighted
training, with the weights calculated from the training subjects only.
Similarly, for multi-label classification, weighted binary cross-entropy was
used, with a separate positive-class weight calculated for each acoustic
source from the corresponding training partition. In the initial backbone
comparison, the pretrained audio backbones were kept frozen to assess their
transferability to neonatal abdominal sounds under a common training setting.
Subsequent framework-development experiments investigated parameter-efficient
backbone adaptation using LoRA together with alternative HCF
fusion and auxiliary-supervision configurations. Model selection and early
stopping were based exclusively on validation data from the neonates in non-test sets.

To examine the contribution of the main framework components, ablation
experiments were conducted using BEATs as the backbone. The experiments
compared frozen and LoRA-adapted backbone representations in combination with
alternative HCF fusion and auxiliary-supervision
configurations. The complete NeoGut configuration was subsequently evaluated
using BEATs, AST, and HuBERT to assess whether the framework could be applied
across different pretrained audio backbones.

The additional AudioSet-derived and reference-noise recordings described in
Section~\ref{subsec:multilabel} were incorporated only into the training
partition of each fold and were excluded from validation and testing.
Evaluation was therefore performed exclusively on the held-out neonate in each fold. HSMM temporal parameters were estimated from the
training subjects, while the validation data were used to select the relevant
post-processing parameters before evaluation on the held-out neonate.

\subsection{Evaluation Metrics}
\label{subsec:metrics}

For binary peristaltic-sound detection, performance was evaluated using
accuracy, area under the receiver operating characteristic curve (AUC),
macro-averaged F1, weighted F1, recall, precision, and F1-score. Confusion
matrices were additionally used to summarize true-positive, true-negative,
false-positive, and false-negative predictions. Given the class imbalance
between peristaltic and non-peristaltic windows, F1-based measures and AUC
were considered alongside overall accuracy.

For multi-label acoustic-source recognition, precision, recall, and F1-score
were calculated separately for each of the four acoustic sources. Overall
performance was summarized using micro-averaged F1, macro-averaged F1,
weighted F1, and sample-averaged F1. Micro-F1 was calculated by aggregating
true-positive, false-positive, and false-negative predictions across all
labels before computing the F1-score, whereas macro-F1 was calculated as the
unweighted mean of the four label-specific F1-scores, giving equal importance
to each acoustic source regardless of prevalence. Sample-averaged F1 was
calculated for each analysis window and subsequently averaged across all
held-out windows.

All reported metrics were calculated by pooling predictions from the held-out
neonates across all subject-independent cross-validation folds.

\section{Results}
\label{sec:results}

\subsection{Binary Peristaltic-Sound Detection}
\label{subsec:res_binary}

An ablation analysis was conducted by sequentially adding the main components of the binary framework. As shown in Table~\ref{tab:binary_ablation}, adding the BiGRU to the AST representation increased the macro-F1 from 0.746 to 0.811. Incorporating HCF further increased the macro-F1 to 0.820, while the subsequent addition of attention produced the best overall performance, with an accuracy of 0.936 and a macro-F1 of 0.834. 

\begin{table}[!tb]
\caption{Ablation Analysis of the Binary Framework With Components Added Sequentially (NP: Non-Peristaltic)}
\label{tab:binary_ablation}
\centering
\footnotesize
\setlength{\tabcolsep}{3.0pt}
\renewcommand{\arraystretch}{1.15}
\begin{tabular}{lccccc}
\toprule
\textbf{Configuration} & \textbf{ACC} & \textbf{MA-F1} & \textbf{MA-REC} &
\textbf{NP-F1} & \textbf{NP-REC} \\
\midrule
AST         & 0.897 & 0.746 & 0.751 & 0.550 & 0.562 \\
+ BiGRU     & 0.929 & 0.811 & 0.793 & 0.662 & 0.616 \\
+ HCF       & 0.934 & 0.820 & 0.795 & 0.677 & 0.616 \\
+ Attention & \textbf{0.936} & \textbf{0.834} & \textbf{0.826} &
\textbf{0.704} & \textbf{0.685} \\
+ HSMM      & 0.934 & 0.827 & 0.813 & 0.691 & 0.658 \\
\bottomrule
\end{tabular}
\end{table}

HSMM-based temporal post-processing was additionally applied to the complete model but did not improve performance: accuracy decreased from 0.936 to 0.934 and macro-F1 from 0.834 to 0.827. The predictions before HSMM post-processing were therefore retained for the final binary model.

Based on the ablation analysis, the complete AST--HCF--BiGRU--attention configuration was retained as the final binary model and compared with the previous ensemble model~\cite{ref10} under the same noise-aware experimental setting. As shown in
Table~\ref{tab:binary_results}, the proposed model improved performance over the previous ensemble model ~\cite{ref10} under the same noise-aware setting across all metrics except precision.
\begin{table}[!tb]
\caption{Binary Peristaltic-Sound Detection Under the Noise-Aware Experimental Setting}
\label{tab:binary_results}
\centering
\footnotesize
\setlength{\tabcolsep}{2.7pt}
\renewcommand{\arraystretch}{1.15}
\begin{tabular}{lccccccc}
\toprule
\textbf{Model} & \textbf{ACC} & \textbf{AUC} & \textbf{MA-F1} &
\textbf{W-F1} & \textbf{REC} & \textbf{PRE} & \textbf{F1} \\
\midrule
Previous ensemble~\cite{ref10} &
0.920 & 0.694 & 0.732 & 0.912 & 0.937 & \textbf{0.975} & 0.956 \\
Proposed AST model &
\textbf{0.936} & \textbf{0.925} & \textbf{0.834} & \textbf{0.935} & \textbf{0.967} & 0.961 & \textbf{0.964} \\
\bottomrule
\end{tabular}
\end{table}
The most pronounced difference was observed in
AUC, which increased from 0.694 to 0.925. The previous ensemble had slightly
higher peristaltic-class precision (0.975 versus 0.961), whereas the proposed
model showed higher recall (0.967 versus 0.937) and F1-score (0.964 versus
0.956).

\subsection{Multi-Label Classification}
\label{subsec:res_multilabel}

The initial multi-label experiments compared AST, HuBERT, and BEATs as frozen feature extractors under the same experimental setting. The three backbones showed different performance patterns, with BEATs yielding micro-F1 and macro-F1 scores of 0.8594 and 0.8162, respectively (Table~\ref{tab:backbone_comparison}). BEATs was subsequently used as the reference backbone for framework development and ablation experiments. After development of the complete NeoGut architecture, the same framework was evaluated with all three pretrained backbones.

\begin{table}[!tb]
\caption{Comparison of Pretrained Audio Backbones for Multi-Label
Classification}
\label{tab:backbone_comparison}
\centering
\small
\setlength{\tabcolsep}{6pt}
\renewcommand{\arraystretch}{1.15}
\begin{tabular}{lccc}
\toprule
\textbf{Backbone} & \textbf{Micro-F1} & \textbf{Macro-F1} & \textbf{W-F1} \\
\midrule
AST    & 0.8579 & 0.8069 & 0.8583 \\
HuBERT & 0.8342 & 0.7669 & 0.8338 \\
BEATs  & \textbf{0.8594} & \textbf{0.8162} & \textbf{0.8594} \\
\bottomrule
\end{tabular}
\end{table}

Following the backbone comparison, handcrafted acoustic features were
incorporated alongside the BEATs representation. Feature-selected subsets
containing 32, 64, and 128 features were compared with the complete
214-feature set. 
The complete feature set produced the highest scores across all three evaluation metrics (Table~\ref{tab:hcf_selection}).
The full 214-feature representation was therefore retained for the subsequent
framework-development experiments.

\begin{table}[!tb]
\caption{Handcrafted Feature Selection Using the BEATs Backbone}
\label{tab:hcf_selection}
\centering
\small
\setlength{\tabcolsep}{6pt}
\renewcommand{\arraystretch}{1.15}
\begin{tabular}{lccc}
\toprule
\textbf{Feature Set} & \textbf{Micro-F1} & \textbf{Macro-F1} &
\textbf{Samples-F1} \\
\midrule
No HCF (0)  & 0.8594 & 0.8162 & 0.8422 \\
FS-32       & 0.8570 & 0.8142 & 0.8417 \\
FS-64       & 0.8609 & 0.8168 & 0.8450 \\
FS-128      & 0.8554 & 0.8110 & 0.8374 \\
Full (214)  & \textbf{0.8643} & \textbf{0.8201} & \textbf{0.8513} \\
\bottomrule
\end{tabular}
\end{table}

\subsection{Ablation Experiments}
The ablation experiments additionally examined the effects of external
augmentation, window duration, and temporal modeling using the BEATs-only
configuration. As shown in Table~\ref{tab:multilabel_ablation}, 
external augmentation
improved performance across the reported metrics. Among the evaluated window
durations, the 6-s window provided the best overall performance and was
therefore retained. Adding a BiGRU did not improve performance over the
BEATs-only configuration and was not retained.

The effects of backbone adaptation and HCF design were also
examined using BEATs. Introducing LoRA with the single-branch configuration
resulted in little change in macro-F1 compared with the frozen counterpart
(0.8211 versus 0.8201). In contrast, the dual-branch configuration with
auxiliary rubbing-noise supervision performed less well when the backbone
remained frozen, reducing macro-F1 to 0.8012. When combined with LoRA
adaptation, however, this configuration achieved a micro-F1 of 0.8653 and a
macro-F1 of 0.8281, the highest macro-F1 among the four configurations. The
rubbing-noise F1-score also increased to 0.6882, compared with 0.6611 for
the frozen single-branch configuration (Table~\ref{tab:multilabel_ablation}).

\begin{table}[!tb]
\caption{Ablation Analysis of the Multi-Label Classification Framework
Using the BEATs Backbone Before HSMM-Based Temporal Post-Processing.
Single denotes a single HCF fusion branch, whereas Dual denotes separate
general and rub-sensitive HCF branches with auxiliary rubbing-noise
supervision.}
\label{tab:multilabel_ablation}
\centering
\footnotesize
\setlength{\tabcolsep}{2.0pt}
\renewcommand{\arraystretch}{1.12}

\begin{tabular}{@{}llcccc@{}}
\toprule
\textbf{Configuration} & \textbf{HCF Config.} &
\textbf{Micro-F1} & \textbf{Macro-F1} &
\textbf{Rub F1} & \textbf{Env F1} \\
\midrule

\multicolumn{6}{l}{\textit{\textbf{External augmentation (6-s window)}}} \\
\midrule

Without augmentation & None &
0.7846 & 0.7573 & 0.6316 & 0.7198 \\

With augmentation & None &
\textbf{0.8594} & \textbf{0.8162} & \textbf{0.6688} & \textbf{0.7393} \\

\midrule
\multicolumn{6}{l}{\textit{\textbf{Window duration (with external augmentation)}}} \\
\midrule

4-s window & None &
0.8502 & 0.7954 & 0.6248 & 0.7096 \\

\textbf{6-s window} & None &
\textbf{0.8594} & \textbf{0.8162} &
0.6688 & \textbf{0.7393} \\

8-s window & None &
0.8547 & 0.8128 & \textbf{0.6729} & 0.7080 \\

\midrule
\multicolumn{6}{l}{\textit{\textbf{Temporal modeling (6-s window with external augmentation)}}} \\
\midrule

BEATs only & None &
\textbf{0.8594} & \textbf{0.8162} & \textbf{0.6688} & \textbf{0.7393} \\

+ BiGRU & None &
0.8437 & 0.7864 & 0.6594 & 0.6339 \\

\midrule
\multicolumn{6}{l}{\textit{\textbf{Feature fusion and backbone adaptation}}} \\
\midrule

Frozen BEATs & Single &
0.8643 & 0.8201 & 0.6611 & 0.7521 \\

LoRA BEATs & Single &
0.8597 & 0.8211 & 0.6599 & \textbf{0.7809} \\

Frozen BEATs & Dual &
0.8518 & 0.8012 & 0.6544 & 0.6951 \\

LoRA BEATs & Dual &
\textbf{0.8653} & \textbf{0.8281} &
\textbf{0.6882} & 0.7725 \\

\bottomrule
\end{tabular}
\end{table}

Based on these framework-development experiments, the LoRA-adapted
dual-branch configuration with auxiliary rubbing-noise supervision was
selected as the complete NeoGut architecture for the subsequent experiments.
The complete architecture was then evaluated with BEATs, AST, and HuBERT,
resulting in NeoGut-BEATs, NeoGut-AST, and NeoGut-HuBERT, respectively.

\begin{table}[!tb]
\caption{Effect of HSMM-Based Temporal Post-Processing on the NeoGut
Configurations}
\label{tab:hsmm_effect}
\centering
\small
\setlength{\tabcolsep}{4pt}
\renewcommand{\arraystretch}{1.15}
\begin{tabular}{lcccc}
\toprule
\multirow{2}{*}{\textbf{Model}} &
\multicolumn{2}{c}{\textbf{Before HSMM}} &
\multicolumn{2}{c}{\textbf{After HSMM}} \\
\cmidrule(lr){2-3}\cmidrule(lr){4-5}
& \textbf{Micro-F1} & \textbf{Macro-F1}
& \textbf{Micro-F1} & \textbf{Macro-F1} \\
\midrule
NeoGut-BEATs  & 0.8653 & 0.8281 & 0.8777 & 0.8372 \\
NeoGut-HuBERT & 0.8389 & 0.7769 & 0.8624 & 0.8030 \\
NeoGut-AST    & \textbf{0.8724} & \textbf{0.8297} & \textbf{0.8820} & \textbf{0.8430} \\
\bottomrule
\end{tabular}
\end{table}

Table~\ref{tab:hsmm_effect} summarizes the effect of HSMM-based temporal
post-processing on the three NeoGut configurations, each representing the
complete framework instantiated with a different pretrained backbone. Unlike
the initial frozen-backbone comparison in Table~\ref{tab:backbone_comparison},
these results reflect the performance of each backbone within the complete
NeoGut framework and therefore do not represent a direct ranking of the
backbone representations alone. Both micro-F1 and macro-F1 increased for all
three configurations. NeoGut-AST achieved the highest post-HSMM performance,
with a micro-F1 of 0.8820 and a macro-F1 of 0.8430. NeoGut-BEATs achieved
corresponding scores of 0.8777 and 0.8372, while NeoGut-HuBERT improved from
0.8389 to 0.8624 in micro-F1 and from 0.7769 to 0.8030 in macro-F1.
Per-label performance of the three NeoGut configurations is reported in
Table~\ref{tab:labelwise_multilabel_results}.

For comparison, the HuBERT-based framework described in~\cite{ref13} and the
AST-based framework in~\cite{ref14} were adapted to the present four-label
neonatal classification task and evaluated using subject-level LOSOCV, while
retaining their method-specific preprocessing and analysis settings. Consequently, the label-support counts for the adapted comparator methods
differ from those reported in Table~I, which correspond to the 6-s analysis
windows used in the proposed multi-label framework. This difference arises
from the method-specific segmentation settings and does not reflect a change
in the underlying neonatal recordings or annotations.

\begin{table}[!tb]
\caption{Overall Comparison of Previous Methods and the Proposed NeoGut
Configurations After HSMM-Based Temporal Post-Processing}
\label{tab:overall_multilabel_results}
\centering
\small
\setlength{\tabcolsep}{4pt}
\renewcommand{\arraystretch}{1.15}

\begin{tabular}{lcccc}
\toprule
\textbf{Model} &
\textbf{Micro-F1} & \textbf{Macro-F1} &
\textbf{W-F1} & \textbf{Samples-F1} \\
\midrule

Adapted HuBERT
& \multirow{2}{*}{0.8023}
& \multirow{2}{*}{0.5407}
& \multirow{2}{*}{0.7218}
& \multirow{2}{*}{0.7923} \\
method~\cite{ref13}
& & & & \\

Adapted AST
& \multirow{2}{*}{0.7681}
& \multirow{2}{*}{0.7046}
& \multirow{2}{*}{0.7704}
& \multirow{2}{*}{0.6835} \\
method~\cite{ref14}
& & & & \\

NeoGut-BEATs
& 0.8777 & 0.8372 & 0.8763 & 0.8685 \\

NeoGut-HuBERT
& 0.8624 & 0.8030 & 0.8577 & 0.8481 \\

NeoGut-AST
& \textbf{0.8820} & \textbf{0.8430} &
\textbf{0.8801} & \textbf{0.8711} \\

\bottomrule
\end{tabular}
\end{table}

\begin{table*}[!t]
\caption{Label-Wise Comparison of Previous Methods and the Proposed NeoGut
Configurations After HSMM-Based Temporal Post-Processing}
\label{tab:labelwise_multilabel_results}
\centering
\footnotesize
\renewcommand{\arraystretch}{1.12}
\setlength{\tabcolsep}{14pt}

\begin{tabular}{llccccc}
\toprule
\textbf{Model} & \textbf{Label} &
\textbf{Precision} & \textbf{Recall} & \textbf{F1} &
\textbf{TP} & \textbf{FN} \\
\midrule

\multirow{4}{*}{Adapted HuBERT method~\cite{ref13}}
& Peristaltic sound   & 0.8570 & \textbf{1.0000} & 0.9230 & 2452 & 0 \\
& Heart sound         & 0.8238 & \textbf{1.0000} & 0.9034 & 2357 & 0 \\
& Rub noise           & 0.6760 & 0.2238 & 0.3363 & 169  & 586 \\
& Environmental noise & 0.0000 & 0.0000 & 0.0000 & 0    & 873 \\
\midrule

\multirow{4}{*}{Adapted AST method~\cite{ref14}}
& Peristaltic sound   & \textbf{0.9313} & 0.8525 & 0.8902 & 1410 & 244 \\
& Heart sound         & \textbf{0.8645} & 0.8112 & 0.8370 & 1250 & 291 \\
& Rub noise           & 0.5672 & 0.6827 & 0.6196 & 540  & 251 \\
& Environmental noise & 0.5126 & 0.4366 & 0.4715 & 265  & 342 \\
\midrule

\multirow{4}{*}{NeoGut-BEATs}
& Peristaltic sound   & 0.9298 & 0.9980 & \textbf{0.9627} & 2451 & 5 \\
& Heart sound         & 0.8574 & 0.9873 & 0.9178 & 2260 & 29 \\
& Rub noise           & 0.6553 & 0.7248 & 0.6883 & 848  & 322 \\
& Environmental noise & \textbf{0.8494} & 0.7211 & \textbf{0.7800} & 654 & 253 \\
\midrule

\multirow{4}{*}{NeoGut-HuBERT}
& Peristaltic sound   & 0.9225 & 0.9837 & 0.9521 & 2416 & 40 \\
& Heart sound         & 0.8584 & 0.9961 & \textbf{0.9221} & 2280 & 9 \\
& Rub noise           & \textbf{0.7247} & 0.7111 & 0.7179 & 832  & 338 \\
& Environmental noise & 0.6576 & 0.5865 & 0.6200 & 532  & 375 \\
\midrule

\multirow{4}{*}{NeoGut-AST}
& Peristaltic sound   & 0.9226 & 0.9947 & 0.9573 & 2443 & 13 \\
& Heart sound         & 0.8581 & 0.9930 & 0.9206 & 2273 & 16 \\
& Rub noise           & 0.7045 & \textbf{0.7436} & \textbf{0.7235} & 870 & 300 \\
& Environmental noise & 0.8029 & \textbf{0.7409} & 0.7706 & 672 & 235 \\
\bottomrule
\end{tabular}

\vspace{2pt}
\parbox{\textwidth}{%
\footnotesize

\textit{Note:} Label-support counts for the adapted literature methods differ
from those in Table~I because the segmentation settings of the original
methods were retained. Different window lengths and segmentation settings
result in different numbers of windows overlapping each annotated acoustic
label.
}
\end{table*}

The two literature-based methods showed different performance patterns when
adapted to the multi-label task. Adapted HuBERT~\cite{ref13} achieved a
micro-F1 of 0.8023 and a macro-F1 of 0.5407, whereas Adapted
AST~\cite{ref14} achieved corresponding scores of 0.7681 and 0.7046.
In comparison, after HSMM-based temporal post-processing, the NeoGut
configurations achieved micro-F1 scores ranging from 0.8624 to 0.8820 and
macro-F1 scores from 0.8030 to 0.8430
(Table~\ref{tab:overall_multilabel_results}).

At the label level, peristaltic-sound recognition was consistently strong
across the three NeoGut configurations, with F1-scores above 0.95.
NeoGut-BEATs achieved the highest peristaltic-sound and environmental-noise
F1-scores, at 0.9627 and 0.7800, respectively. NeoGut-HuBERT achieved the
highest heart-sound F1-score of 0.9221, while NeoGut-AST achieved the highest
rubbing-noise F1-score of 0.7235. These results indicate that the relative performance of the pretrained backbones depended on the target acoustic source within the complete NeoGut framework.

\section{Discussion}
\label{sec:discussion}

This study investigated neonatal abdominal acoustics through binary peristaltic-sound detection with noise-aware training and multi-label recognition of co-occurring acoustic sources. The proposed binary model improved performance compared with a previously developed neonatal method under the same noise-aware setting, while the multi-label experiments demonstrated the transferability of pretrained audio representations to neonatal recordings. When implemented with three substantially different pretrained backbones, the backbone-agnostic NeoGut framework outperformed the adapted literature-based methods in every case, and its performance depended on the combination of backbone adaptation, HCF, auxiliary supervision, and temporal post-processing.

To further assess the proposed framework, the HuBERT-based approach of~\cite{ref13} and the AST-based approach of~\cite{ref14} were adapted to the present four-label neonatal classification task and evaluated using subject-level LOSOCV while retaining their method-specific preprocessing and analysis settings. Under this evaluation, both adapted approaches achieved lower overall F1 measures than the NeoGut configurations. These comparisons should, however, be interpreted as indirect. Both approaches were originally developed for adult bowel-sound recordings and for bowel-sound detection or pattern classification, rather than for the four acoustic-source labels considered here, and their adaptation to the present task may not reflect their optimal performance. The results therefore indicate the benefit of a framework designed specifically for multi-label neonatal abdominal-sound analysis, rather than a direct ranking of the original methods.

Performance across the three NeoGut configurations further demonstrates the versatility of the backbone-agnostic framework. No single pretrained backbone achieved the highest performance across all acoustic sources. NeoGut-AST achieved the highest overall micro-F1 and macro-F1 and the highest rubbing-noise F1-score, whereas NeoGut-BEATs achieved the highest F1-scores for peristaltic sound and environmental noise, and NeoGut-HuBERT achieved the highest F1-score for heart sound. These differences indicate that the pretrained representations provide different label-specific strengths within the same multi-label architecture. The flexible design of NeoGut therefore allows the backbone to be selected according to the acoustic sources most relevant to the intended application, such as prioritising peristaltic-sound recognition for bowel monitoring. More broadly, the backbone-agnostic formulation allows new pretrained audio representations to be incorporated and evaluated within the same framework as foundation audio models continue to evolve, without changing the overall multi-label formulation.

The incorporation of handcrafted acoustic features provided complementary
information to the pretrained representation. Although pretrained audio
backbones capture high-level acoustic patterns learned from large external
audio datasets, the handcrafted representation explicitly characterizes
temporal, spectral, cepstral, wavelet, and other signal properties relevant to
the neonatal abdominal recordings. Among the evaluated feature subsets,
retaining the complete HCF representation produced the highest
overall performance, suggesting that useful information was distributed
across multiple feature groups rather than being confined to a smaller
selected subset. The ablation experiments further showed that the effect of
LoRA adaptation depended on the downstream feature-fusion and
auxiliary-supervision configuration. LoRA produced little change in macro-F1
when applied to the single-branch HCF configuration, while the
dual-branch configuration with auxiliary rubbing-noise supervision did not
improve performance when combined with a frozen BEATs backbone. In contrast,
combining LoRA adaptation with the dual-branch and auxiliary configuration
produced the highest macro-F1 among the evaluated BEATs configurations and
improved rubbing-noise recognition. This pattern suggests that limited
adaptation of the pretrained representation may be more useful when coupled
with task-specific feature separation and auxiliary supervision than when
introduced independently.

Temporal information was incorporated at different stages of the binary and multi-label pipelines, using BiGRU-based sequence modelling within the classifier and HSMM-based temporal modelling during post-processing. In the binary task, adding the BiGRU substantially improved performance, whereas subsequent HSMM-based temporal post-processing provided no further benefit and was therefore not retained. In contrast, adding a BiGRU to the multi-label BEATs configuration reduced performance and was not retained, whereas label-specific HSMM post-processing improved both micro-F1 and macro-F1 across all three complete NeoGut configurations. The magnitude of the HSMM improvement varied across backbones and acoustic sources, with NeoGut-HuBERT showing the largest increase in macro-F1. These findings suggest that the benefit of temporal modelling depends not only on the classification task but also on where temporal information is incorporated in the processing pipeline. For multi-label recognition, independently modelling the temporal persistence and state-duration characteristics of each acoustic source after window-level classification may be more appropriate than introducing a shared recurrent representation before classification.

From a practical perspective, the multi-label formulation provides information that is particularly relevant to neonatal monitoring, where abdominal recordings may contain weak bowel sounds together with cardiac activity, handling artefacts, respiratory-support noise, and environmental interference. Treating all non-peristaltic activity as a single class does not distinguish among these different acoustic sources, whereas the multi-label formulation allows gastrointestinal activity to be recognized while explicitly characterizing co-occurring physiological and non-physiological interference. This capability may be particularly important for future long-term or continuous bowel monitoring. Because conventional auscultation captures less than 1\% of a 24-h period~\cite{ref5}, longer recordings could provide a more complete picture of gastrointestinal activity, but they would also require automated identification of the periods that contain peristaltic activity and if the interference present at the same time. Multi-label source recognition could allow clinicians to review only the segments of interest, such as those containing peristalsis or periods with no detectable peristaltic activity, while also knowing whether substantial rubbing or environmental interference was present.

The same information could also serve as an indicator of recording quality. For shorter recordings, particularly those acquired by less experienced users or by parents, the identified acoustic sources could provide feedback on whether useful peristaltic activity has been captured or whether the recording should be repeated under less noisy conditions. In future works, identifying individual noise sources could support source-specific denoising or separation, and the source labels could provide a quantitative and objective way to assess whether denoising reduces the identified interference while preserving detectable peristaltic activity. These capabilities could ultimately contribute to an automated abdominal-sound quality index. Evaluation during longer and less controlled recordings will, however, be required to determine the suitability of the framework for extended neonatal monitoring.

Several limitations should be considered when interpreting these findings. First, the study was conducted on recordings from 49 neonates, and although subject-independent LOSOCV evaluation was used to reduce subject-level leakage, validation on a larger and independent neonatal cohort is required to establish the generalizability of the findings. The cohort also covered a broad range of gestational ages at birth (27--43 weeks) and postnatal ages at recording (1--133 days). Given the developmental maturation of gastrointestinal motility in preterm infants~\cite{ref1}, bowel-sound characteristics may vary with gestational and postnatal age. However, the limited cohort size prevented a reliable evaluation of model performance across this age range. Second, the four acoustic-source labels were imbalanced, with substantially fewer positive windows for rubbing and environmental noise than for peristaltic and heart sounds. This imbalance, together with the acoustic variability within these noise categories, have contributed to their lower classification performance. Third, the four-label formulation grouped several interference types into a single environmental-noise label. This limitation is particularly relevant to environmental noise, which represents a more heterogeneous acoustic category than the other three, more narrowly defined acoustic categories. Environmental noise could be further divided into categories such as infant crying, respiratory-support noise, and talking, but the small number of examples available for these individual categories did not allow them to be modelled as separate labels. Future work should therefore evaluate the framework on larger and more diverse neonatal datasets, extend the label set to finer-grained interference categories, investigate more detailed temporal localization of concurrent acoustic events, and assess its robustness during longer and less controlled recordings. Prospective evaluation will also be necessary to determine the potential clinical utility of multi-label abdominal acoustic monitoring in neonatal care.

\section{Conclusion}
\label{sec:conclusion}

This study presented a framework for neonatal bowel-sound analysis that
combines robust peristaltic-sound detection with multi-label recognition of
co-occurring acoustic sources. The proposed approach improved binary
peristaltic-sound detection with noise-aware training and extended neonatal
abdominal-sound analysis beyond the conventional peristaltic/non-peristaltic
formulation by simultaneously identifying peristaltic sound, heart sound,
rubbing noise, and environmental noise. The multi-label experiments
demonstrated the transferability of pretrained audio representations to
neonatal abdominal recordings, while the framework-development experiments
showed that the benefit of parameter-efficient adaptation depended on its
combination with the HCF and auxiliary-supervision design.
NeoGut was implemented with three substantially different pretrained
backbones, and no single backbone performed best across all acoustic sources:
NeoGut-AST achieved the highest overall micro-F1 and macro-F1, while
NeoGut-BEATs achieved the highest F1-scores for peristaltic sound and
environmental noise, and NeoGut-HuBERT achieved the highest F1-score for heart
sound. This versatility allows the backbone to be selected according to the
acoustic sources most relevant to the intended application, and new
pretrained audio models to be incorporated within the same framework as they
become available. The resulting NeoGut framework combined pretrained audio
representations, handcrafted acoustic information, task-specific adaptation,
and temporal post-processing to characterize multiple acoustic sources within
neonatal abdominal recordings. By distinguishing gastrointestinal activity
from co-occurring physiological and non-physiological sounds, the proposed
framework provides a basis for more informative automated analysis of the
neonatal abdominal acoustic environment. Further validation on larger,
independent neonatal cohorts and during longer-duration recordings will be
important for establishing its generalizability and potential utility in
neonatal monitoring.

\section*{Code Availability}
The source code for the proposed NeoGut framework, including the
NeoGut-BEATs, NeoGut-AST, and NeoGut-HuBERT implementations, is publicly available at \url{https://bitbucket.org/fmarzbanrad/neogut/} under the Creative Commons Attribution-NonCommercial 4.0 International (CC BY-NC 4.0)
license.

\section*{Acknowledgment}
Stephanie Morakeas is supported by a PhD Research Grant from the Cerebral Palsy Alliance (PHD04123) and an Australian Government Research Training Program (RTP) Scholarship.

\end{document}